\documentclass[conference]{IEEEtran}
\IEEEoverridecommandlockouts
\usepackage{cite}
\usepackage{amsmath,amssymb,amsfonts}
\usepackage{algorithm}
\usepackage{algorithmic}
\usepackage{graphicx}
\usepackage{textcomp}
\usepackage{xcolor}
\usepackage{tabularx}
\usepackage{listings}

\def\BibTeX{{\rm B\kern-.05em{\sc i\kern-.025em b}\kern-.08em
    T\kern-.1667em\lower.7ex\hbox{E}\kern-.125emX}}
\begin{document}

\title{
SLA-Aware Cloud Integration in\\Software-Defined Vehicle E/E Architectures
}

\author{\IEEEauthorblockN{Yifan Du, Nan Li, Shuo Li, Jiayin Zhang, Hao Sun}
\IEEEauthorblockA{\textit{Corporate Research, Robert Bosch GmbH}, Shanghai, China \\
{yifan.du $\vert$ nan.li3 $\vert$ shuo.li1 $\vert$ jiayin.zhang $\vert$ hao.sun4}@cn.bosch.com}
}

\maketitle

\begin{abstract}
Automotive E/E architectures are converging on centralized compute and service-oriented designs, making vehicle-cloud integration a practical necessity for software-defined vehicles. In this industry paper, we focus on deployability under current public-network conditions rather than idealized assumptions.
We show that the central challenge is not basic connectivity, but the absence of explicit service-level agreements (SLAs) linking timing, authority, and fallback semantics across the vehicle-cloud boundary. A multi-day, real-world vehicle-cloud RPC latency study demonstrates that median performance supports non-critical offloading, while mobility-driven tail events routinely violate hard real-time constraints.
To address this gap, we present an SLA-aware vehicle-cloud SOA with a deployable Cloud Adapter that enforces per-request deadlines, discards late results, triggers local fallbacks, and mediates control authority. Based on field observations, we derive practical integration boundaries and a staged offloading roadmap: non-authoritative advisory functions today, expanded support under MEC/QoS in the near term, and selective cooperative functions only under enforceable end-to-end SLAs.
\end{abstract}


\section{Introduction}

Automotive electrical and electronic architectures (EEA) are undergoing a fundamental transformation, shifting from distributed, domain-specific electronic control units (ECUs) toward centralized and zonal compute platforms interconnected by high-bandwidth Ethernet networks \cite{mckinsey_centralized_eea, ethernet_alliance_auto}. This architectural evolution is driven by the increasing functional complexity of advanced driver assistance systems (ADAS), automated driving (AD), cockpit systems, and connected services. To manage this complexity, modern vehicles increasingly adopt service-oriented architectures (SOA), in which functionality is decomposed into reusable services with explicit interfaces and lifecycle management. Together, centralized compute platforms and SOA form the technical foundation of software-defined vehicles (SDV) paradigm \cite{sae_sdv}.

Meanwhile, vehicles are becoming deeply integrated with cloud infrastructures \cite{mundhenk2022reliable, latency}. Cloud services enable fleet monitoring, large-scale data aggregation, AI model training, and continuous over-the-air software updates. From a software engineering perspective, extending SOA beyond the vehicle boundary to incorporate cloud-native services appears architecturally natural: cloud services can be modeled as external service providers accessed through standardized interfaces, preserving the compositional abstractions already employed within the vehicle.

However, this apparent symmetry conceals a fundamental asymmetry in system assumptions. In-vehicle SOA operates within a tightly controlled environment characterized by bounded network latency, predictable execution behavior, and well-defined failure handling. In contrast, cloud communication is subject to latency variability, mobility-induced disruptions, and shared-resource contention \cite{latency}. For real-time and safety-critical automotive applications, system correctness depends not on average performance but on worst-case behavior. Even rare latency outliers can violate timing assumptions, propagate failures through service chains, and ultimately compromise system safety.

This paper addresses the following question: \textit{What role can the cloud safely play in centralized, service-oriented automotive EEA?} We argue that answering this question requires explicit service-level agreements (SLAs) that formally specify authority, timing, and failure-handling semantics across the vehicle-cloud boundary. Practically, we take a forward-looking stance: cloud will be incrementally used for more function offloading as networks, edge compute, and SLA enforcement mature, while hard real-time safety-critical control remains local. To ground this argument empirically, we present a real-world measurement study of vehicle–cloud remote procedure call (RPC) latency and derive architectural implications for SLA-aware vehicle–cloud SOA design.

From an industrial perspective, this boundary is increasingly relevant as OEM programs combine centralized EEA rollouts with aggressive connectivity roadmaps. Without enforceable SLAs and runtime controls, latency variability and authority ambiguities can propagate across the vehicle-cloud boundary and become difficult to reason about at design time.

This paper makes the following contributions:
\begin{itemize}
\item A deployable SLA-aware vehicle-cloud SOA pattern, centered on a Cloud Adapter that enforces authority boundaries, deadline policies, late-data handling, and deterministic fallback behavior.
\item A real-world, multi-day vehicle-cloud RPC latency characterization across driving scenarios, highlighting where soft real-time offloading is practical and where tail latency blocks hard real-time ADAS delegation.
\item An industry-oriented set of deployment guidelines and an incremental offloading roadmap that translate measurements into implementation choices for centralized EEA/SDV programs.
\end{itemize}

\section{Background: SOA and Centralized EEA}
\label{sec:background}

The roadmap of automotive EEA is converging toward centralized computing platforms \cite{bosch_zonal_eea}. While the overall trend is consistent across the industry, current implementations still vary among original equipment manufacturers (OEMs), particularly in the number of zonal control units (ZCUs) and the associated network topologies.

\begin{figure}[htp!]
\centering
\includegraphics[width=0.9\linewidth]{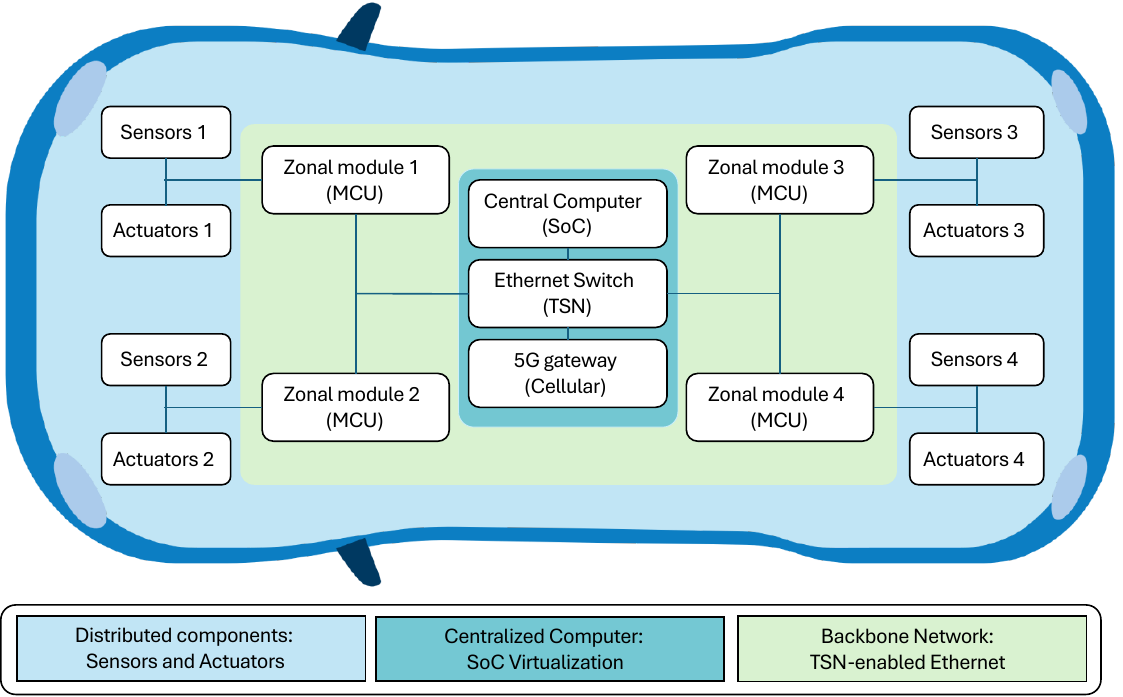}
\caption{Centralized automotive EEA: VCP, ZCUs, Ethernet backbone.}
\label{eea}
\end{figure}

Figure~\ref{eea} illustrates a representative centralized EEA in which a central compute platform hosts ADAS and cockpit functions. A high-bandwidth Ethernet backbone, increasingly augmented with TSN \cite{ieee_tsn_overview}, carries latency/priority-sensitive traffic. ZCUs aggregate sensors/actuators, reduce wiring complexity, and place I/O closer to the vehicle periphery.
Two enablers drive this transition: virtualization to isolate mixed-criticality workloads \cite{elektrobit_mixed_criticality, autosar_overview} on shared SoCs, and TSN \cite{ieee_tsn_overview} to prioritize traffic with bounded latency on the common Ethernet backbone.

Service-oriented architecture (SOA) decomposes functionality into services with explicit interfaces, enabling reuse, independent evolution, and dynamic composition—particularly valuable when domains share compute and network resources.
However, SOA also dissolves the traditional static ownership of functionality. Services may be reused across applications with different criticality levels, invoked dynamically, and deployed on shared platforms. As a result, guarantees that were once implicit in ECU-centric designs—such as timing isolation and fault containment—must now be made explicit at the system level through formal contracts.

Extending SOA to include cloud services appears attractive for several reasons. Cloud platforms offer massive computational resources for perception enhancement, access to rare-event knowledge bases, high-definition map distribution, and fleet-wide data analytics that are impractical to deploy on-board. From an interface perspective, cloud services resemble in-vehicle services—accessed via remote procedure calls or publish–subscribe mechanisms—making integration conceptually straightforward.

Yet cloud environments fundamentally violate key assumptions of in-vehicle operation. Latency is highly variable due to network congestion and mobility-induced handovers. Connectivity can be intermittent or transiently lost during coverage transitions. Multi-tenant cloud infrastructure introduces contention and reduces predictability. These properties are incompatible with hard real-time control loops that require bounded, deterministic response times.

Nevertheless, emerging technologies—such as multi-access edge computing (MEC), 5G/6G QoS slicing, and explicit SLA enforcement—create opportunities for incremental cloud offloading. Industry momentum points toward starting with non-authoritative, soft real-time tasks where occasional latency spikes or missed deadlines can be tolerated through local fallbacks. As network infrastructure matures and contractual guarantees strengthen, the scope of cloud participation can expand—provided that safety-critical authority always remains with the vehicle.

\section{SLA-Centric Vehicle–Cloud Architecture}
\label{sec:architecture}

\begin{figure}[htp!]
\centering
\includegraphics[width=0.95\linewidth]{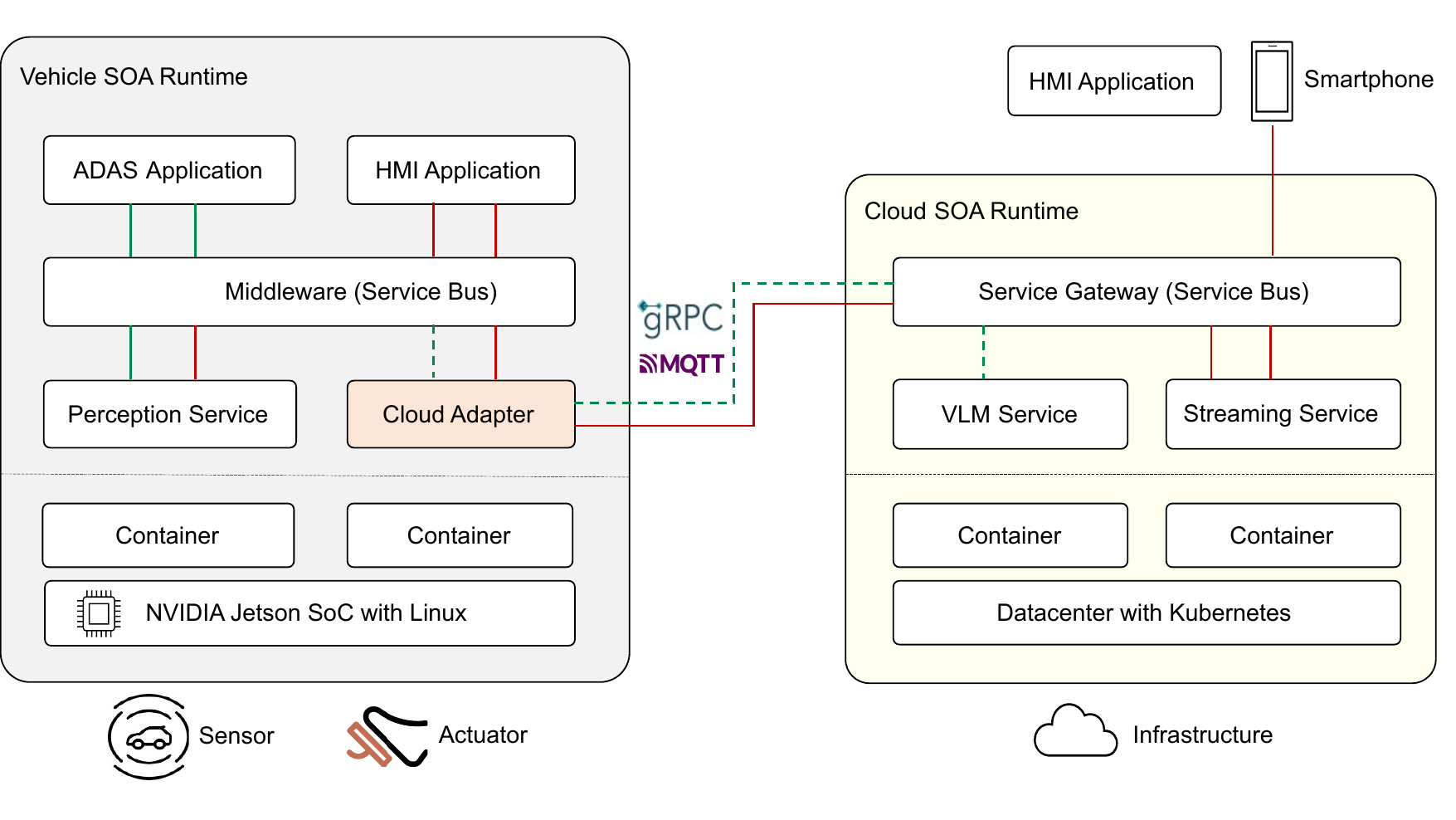}
\caption{Vehicle-centric SOA layers with cloud integration, showing the Cloud Adapter as the mediator between in-vehicle services and cloud endpoints.}
\label{arch}
\end{figure}

Figure~\ref{arch} illustrates the proposed SLA-aware vehicle–cloud SOA architecture. The architecture consists of three main components:
\textbf{Vehicle SOA Runtime:}
ADAS and human-machine interface (HMI) applications interact with in-vehicle services through a middleware service bus (e.g., Data Distribution Service). Safety-critical services, such as perception and planning, execute locally on centralized compute platforms (e.g., NVIDIA Jetson-class SoCs) within containers or isolated execution environments.
\textbf{Cloud Adapter:}
The Cloud Adapter mediates all communication between the vehicle and cloud services using protocols such as gRPC or MQTT. It enforces application-level SLAs by tracking deadlines, discarding late responses, triggering fallback strategies, and mediating control authority.
\textbf{Cloud SOA Runtime:}
Cloud services execute in containers orchestrated by platforms such as Kubernetes. A service gateway interfaces with vehicle-side Cloud Adapters and exposes cloud services as SOA-compatible endpoints.

Together, these component enforce strict boundaries: safety-critical control remains local, while cloud services provide supplementary information without direct actuation authority. Crucially, SLAs and the Cloud Adapter enable staged offloading by expanding non-authoritative cloud roles over time as network QoS and edge resources mature.

Cloud integration must respect three fundamental system properties:
\textbf{Timeliness:} Execution deadlines must be met under worst-case conditions.
\textbf{Robustness:} The system must tolerate latency variability, packet loss, and temporary disconnections.
\textbf{Safety Integrity:} System-level safety must be preserved even when cloud services degrade or fail.
These properties are formalized through application-level SLAs enforced by the Cloud Adapter. Two representative examples are shown below, illustrating the distinct requirements for safety-critical ADAS functions versus non-critical HMI applications.

\lstset{
    basicstyle=\ttfamily\small,
    keywordstyle=\color{blue}\bfseries,
    commentstyle=\color{gray}\itshape,
    frame=single,
    breaklines=true,
    numbers=none,
    showstringspaces=false,
    tabsize=4
}

\begin{lstlisting}
ADAS Application SLA {
  latency.deadline = 20 ms
  dependency.perception = mandatory
  dependency.VLM = optional
  invocation.model = asynchronous
  late_response.policy = discard
  fallback.strategy = local
  control.authority = local_only}
\end{lstlisting}

\begin{lstlisting}
HMI Application SLA {
  latency.deadline = 200 ms
  dependency.perception = mandatory
  dependency.streaming = mandatory
  invocation.model = blocking
  late_response.policy = accept
  degradation.strategy = graceful_ux
  control.authority = cloud_allowed}
\end{lstlisting}

These SLAs make authority and timing constraints explicit, preventing implicit reliance on cloud services for real-time control.
The Cloud Adapter implements SLA enforcement along five dimensions:
\begin{itemize}
  \item \textbf{SLA ingestion and validation:} Parse application contracts (authority, deadlines, invocation model) and reject incompatible configurations at admission time.
  \item \textbf{Deadline tracking and policies:} Start per-request timers; apply discard-late or retry budgets per SLA; surface timeouts to callers deterministically.
  \item \textbf{Fallback orchestration:} Trigger local degradation modes (e.g., cached data, reduced features) and restore nominal operation on recovery.
  \item \textbf{Authority mediation:} Enforce local-only control for safety-critical actuations; gate cloud inputs behind validation and write-protection boundaries.
  \item \textbf{Telemetry and compliance:} Record per-service SLA adherence and expose metrics for fleet monitoring and post hoc analysis.
\end{itemize}

\section{Measurement Study}
\label{sec:measurement}

\subsection{Measurement Setup}

\begin{figure}[htp!]
    \centering
    \includegraphics[width=0.95\linewidth]{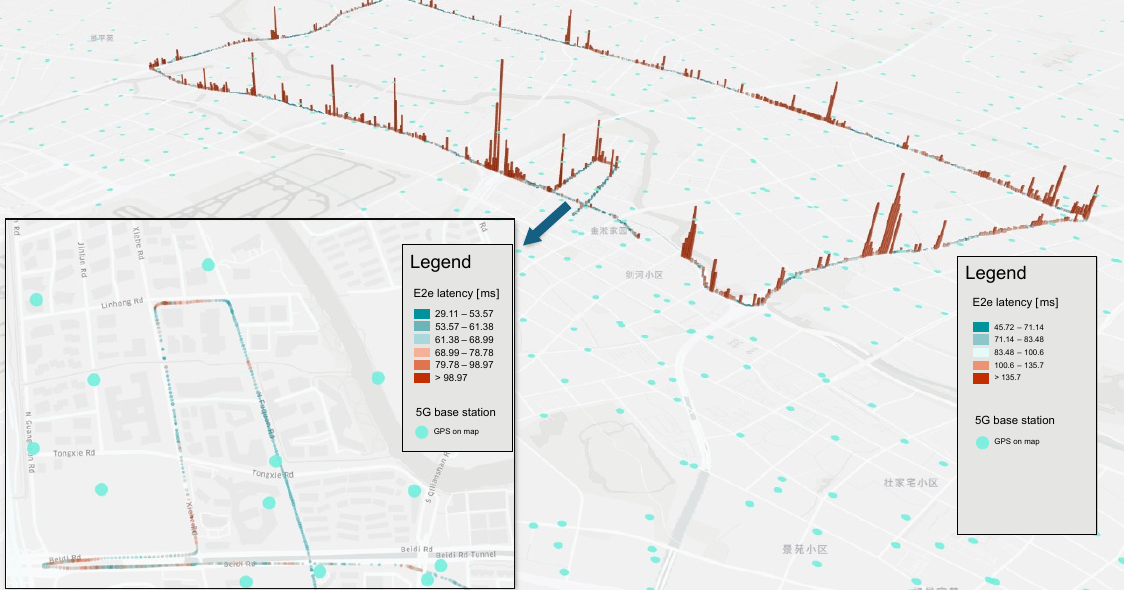}
    \caption{Spatial distribution of RPC latency over one driving trajectory.}
    \label{map}
\end{figure}

To validate the practical SLA boundaries implied by Section~\ref{sec:architecture}, we conducted a systematic vehicle–cloud latency measurement study on a production-representative automotive computing platform over live public cellular networks. Measurements were performed during real-world driving across multiple days and locations, capturing mobility and network variability (Figure~\ref{map}).

A centralized vehicle compute platform (VCP) ran Linux with containerized services and a lightweight SOA runtime. A measurement client issued RPCs and timestamped requests/responses to measure end-to-end RTT, covering in-vehicle processing, cellular uplink/downlink, cloud processing, and return.
Cloud services were hosted on a commercial public cloud provider without artificial traffic shaping or QoS prioritization.
The vehicle used commercial cellular networks during normal driving across urban, suburban, and highway routes. Network conditions included:
(1) Variable radio signal quality, (2) Cell reselection and handover events, (3) Temporary throughput degradation, (4) Short-duration connectivity interruptions.

RPCs were issued periodically during driving and RTTs continuously logged. The resulting dataset supports analysis of median behavior, tail distributions, and transient outliers over extended periods—assessing both average and, critically, worst-case latency relevant to real-time workloads.
We exercised multiple payload sizes (10/50/100~KB) which represents different workloads, e.g. from lightweight perception hints up to moderate feature bundles. Requests followed a fixed-period invocation pattern while the vehicle was in motion.

\subsection{Measurement Findings}
\label{sec:findings}

\begin{figure}[htp!]
\centering
\includegraphics[width=0.95\linewidth]{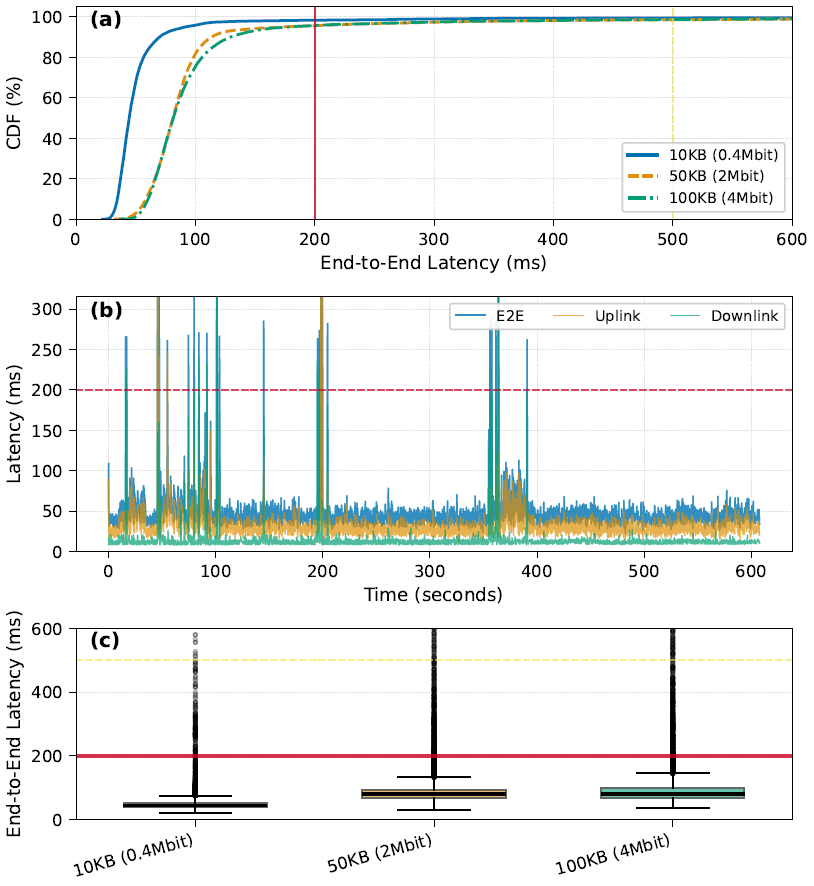}
\caption{Drive test measurement results: (a) cumulative distribution function (CDF) of end-to-end latency across payload sizes with 200~ms and 500~ms SLA markers, (b) temporal variation showing latency component breakdown during urban driving, and (c) statistical comparison via box plots. Results indicate $>$95\% empirical success rate under a 200~ms SLA for soft real-time offloading in this dataset.}
\label{result}
\end{figure}

As shown in Figure~\ref{result}(a), the 10~KB payload achieves 1.7\% SLA violations at 200~ms; larger payloads (50~KB, 100~KB) show 4.2\textendash 4.4\% violations, validating soft real-time feasibility. Figure~\ref{result}(b) reveals network uplink (40\textendash 80~ms) dominates end-to-end latency 
(cloud compute was excluded from the study as it is application-dependent but stable\cite{ethernet_alliance_auto}; requests were issued as zero-compute echo calls to isolate network variability),
suggesting prioritization of network improvements (MEC, QoS slicing) and deadline-aware policies. Figure~\ref{result}(c) shows that P99 latencies exceed 300~ms across all configurations, challenging hard real-time guarantees.

\subsubsection{Tail Behavior and Mobility Impact}

Vehicle\textendash cloud latency is highly skewed: median RTT stays within tens of milliseconds, yet recurring tail spikes exceed typical ADAS budgets (20\textendash 50~ms). Real-time systems must design for worst-case latency, not averages. Mobility amplifies variability: cell reselection, handovers, and coverage transitions introduce abrupt RTT increases and transient unavailability, especially in dense urban environments. These events are unpredictable at the application level and cannot be mitigated through retries without violating timing constraints.

\subsubsection{Environment Variability and Safety Implications}

Urban scenarios exhibit the highest latency variability and the most frequent outliers; highway driving shows more stable medians but occasional extreme spikes. This environment dependence implies applications feasible under controlled conditions may fail across diverse operating contexts. Geographic variability in network infrastructure (cell density, backhaul capacity, operator QoS policies) further amplifies this challenge.

Collectively, these results demonstrate vehicle\textendash cloud communication cannot provide bounded latency or guaranteed availability for real-time ADAS control loops. While medians satisfy soft real-time needs, tail latency frequently violates hard deadlines. Intermittent connectivity and unpredictable spikes undermine fault containment and safety integrity, empirically reinforcing the architectural requirement for explicit SLAs treating cloud dependencies as optional, non-authoritative, and failure-tolerant. The Cloud Adapter mechanisms described in Section~\ref{sec:architecture} (deadlines enforcement, late-response discard, and local fallback activation) are therefore necessary conditions for safe cloud integration.

\subsection{Design Implications and Roadmap}

Cloud participation in automotive systems would grow incrementally, starting with use cases where timing budgets are soft and authority remains local: fleet analytics, HD map updates, rare-event knowledge bases, personalized models, and long-horizon optimization.

Design principles include hybrid execution (safety-critical control remains local), non-authoritative cloud inputs subject to local validation, and explicit SLAs governing deadlines, authority, and fallbacks. Our incremental roadmap: {\bf Today-} advisory analytics and soft real-time tasks over public networks.
{\bf Near-term (MEC/QoS)-} perception hints, V2X fusion, batch proposals validated locally.
{\bf Longer-term (strict SLAs)-} select cooperative perception/planning under end-to-end latency guarantees with MEC and network slicing.
Practical deployment lessons are consistent across trials: separate capability from authority, enforce timing in middleware rather than ad hoc application logic, and treat onboard fallback paths as first-class design artifacts.
Results reflect specific network operators and geographies; compute-intensive workloads would shift latency profiles but not eliminate mobility-driven tails. 

\section{Conclusion and Future Work}

We examined how cloud services can safely complement software-defined vehicles with centralized, service-oriented E/E architectures through a multi-day vehicle–cloud latency study and an SLA-centric architecture.
Our findings caution that cloud services should not hold authoritative control in safety-critical loops. 
We therefore advocate a vehicle-first model in which cloud services remain non-authoritative and are governed by enforceable SLAs, deadline tracking, late-data discard, and local fallbacks via the Cloud Adapter. 
This supports incremental offloading: 
soft real-time tasks today, broader SLA applications as MEC and QoS mature, and full SLA functions enabled by network slicing.
Future work will focus on validating SLA enforcement under broader operators/geographies and integrating confidence-bounded runtime monitoring for deployment assurance.



\bibliographystyle{IEEEtran}
\bibliography{bibliography}

@inproceedings{mundhenk2022reliable,
  title={Reliable distributed systems},
  author={Mundhenk, Philipp and Hamann, Arne and Heyl, Andreas and Ziegenbein, Dirk},
  booktitle={2022 Design, Automation \& Test in Europe Conference \& Exhibition (DATE)},
  pages={287--291},
  year={2022},
  organization={IEEE}
}

@article{mckinsey_centralized_eea,
  author  = {{McKinsey \& Company}},
  title   = {Advanced Semiconductors for the Era of Centralized E/E Architectures},
  journal = {McKinsey Automotive \& Assembly Insights},
  year    = {2023},
  note    = {Industry report},
  url     = {https://www.mckinsey.com/industries/semiconductors/our-insights/advanced-semiconductors-for-the-era-of-centralized-e-e-architectures}
}

@misc{bosch_zonal_eea,
  author       = {{Robert Bosch GmbH}},
  title        = {Vehicle-Centralized, Zone-Oriented E/E Architectures},
  howpublished = {Bosch Mobility Whitepaper},
  year         = {2022},
  note         = {Industry whitepaper},
  url          = {https://www.bosch-mobility.com/en/mobility-topics/ee-architecture/}
}

@book{sae_sdv,
  author    = {Pathrose, P.},
  title     = {Software-Defined Vehicles},
  publisher = {SAE International},
  year      = {2025},
  isbn      = {9780768088310}
}

@article{ieee_tsn_overview,
  author  = {Finn, N.},
  title   = {Introduction to Time-Sensitive Networking},
  journal = {IEEE Communications Standards Magazine},
  volume  = {2},
  number  = {2},
  pages   = {22--28},
  year    = {2018},
  doi     = {10.1109/MCOMSTD.2018.1700052}
}

@misc{ethernet_alliance_auto,
  author       = {{Ethernet Alliance}},
  title        = {Automotive Ethernet: Driving the Future of In-Vehicle Networks},
  howpublished = {Industry consortium whitepaper},
  year         = {2021},
  url          = {https://ethernetalliance.org/technology/automotive-ethernet/}
}

@misc{autosar_overview,
  author       = {{AUTOSAR Consortium}},
  title        = {AUTOSAR Explained},
  howpublished = {Industry standard documentation},
  year         = {2023},
  url          = {https://www.autosar.org/standards/}
}

@misc{elektrobit_mixed_criticality,
  author       = {{Elektrobit Automotive GmbH}},
  title        = {Managing Mixed-Criticality Workloads in Centralized E/E Architectures},
  howpublished = {Industry whitepaper},
  year         = {2022},
  url          = {https://www.elektrobit.com/ee-architecture/}
}

@INPROCEEDINGS{latency,
  author={Li, Nan and Du, Yifan and Li, Shuo and Sun, Hao},
  booktitle={2025 IEEE 102nd Vehicular Technology Conference (VTC2025-Fall)}, 
  title={Latency-Aware Function Offloading with 5G Integration for Intelligent Connected Vehicles}, 
  year={2025},
  volume={},
  number={},
  pages={1-5},
  doi={10.1109/VTC2025-Fall65116.2025.11310495}}

\end{document}